\documentclass[a4paper,12pt]{aastex631}

\makeatletter
\renewenvironment{thebibliography}[1]{%
    \section*{\refname}%
    \@mkboth{\MakeUppercase\refname}{\MakeUppercase\refname}%
    \list{\@biblabel{\@arabic\c@enumiv}}%
    {\settowidth\labelwidth{\@biblabel{#1}}%
        \leftmargin\labelwidth
        \advance\leftmargin\labelsep
        \usecounter{enumiv}%
        \let\p@enumiv\@empty
        \renewcommand\theenumiv{\@arabic\c@enumiv}}%
    \sloppy
    \clubpenalty4000
    \@clubpenalty \clubpenalty
    \widowpenalty4000%
    \sfcode`\.\@m}
    {\def\@noitemerr
    {\@latex@warning{Empty `thebibliography' environment}}%
    \endlist}
\makeatother

\begin{document}

\title{IR all-sky camera of the ``Astro-M'' complex}
\author{Emelianov E.V.}
\affiliation{Special Astrophysical Observatory of the Russian Academy of Sciences (SAO RAS), Nizhny
Arkhyz, Russia.}
\journalinfo{XIV All-Russian Scientific Conference ``System Synthesis and Applied Synergetics'',
2026, Nizhny Arkhyz, Russia}

\begin{abstract}
The automation of the ``Astro-M'' 0.5-metre telescope complex has evolved from fully ``manual'' to
``semi-automated'' operation. However, the decision to start current night observations remains with
the responsible observer. To fully automate this process it became necessary to supplement the
all-sky optical camera system with an infrared camera, which allows us not only to determine
cloudiness but also to estimate image quality based on the level of precipitated moisture in the
air. The camera is currently undergoing trial operation and is being integrated into the ``Astro-M''
complex's general meteorological service.
\end{abstract}


\section*{Introduction}

The ``Astro-M'' complex was founded in~2017 at the upper scientific site of SAO RAS, 400\,m from the
6-metre BTA~telescope. At present the complex consists of five 0.5-m ``Astrosib RC500'' telescopes
of the Ritchey-Chr\'etien system (Russia). Two of them are mounted on an equatorial ``German'' mount
``10micron GM4000HPS'' (Italy), the remaining three~--- on a ``fork'' equatorial mount ``Astrosib
FM-700'' (Russia). One telescope is placed in an ``all-sky'' dome ``Baader Allsky Dome 4.5''
(Germany), the remaining four~--- in ``Astrosib ASD-4.5'' domes. Thus, the complex is a fairly
heterogeneous structure of equipment. Some problems of developing the software for the complex are
described earlier~\citep{Emelianov2024}.

At present, three telescopes of the complex have not yet been put into operation (the ``Astrosib''
mounts required full development of a control system, since for them there was no high-level
application software with a free licence at all), for the two with ``10micron'' mounts a software
complex\footnote{\url{https://github.com/eddyem/small\_tel}} has been developed, allowing
observations in a ``semi-automatic'' mode. To decide whether automatic start of observations is
possible, a set of information sources is used:

\begin{itemize}
\item ultrasonic weather station WXA100-06;
\item Reinhard weather station with mechanical anemometer;
\item optical rain sensor Hydreon RG-11;
\item a lightning detector developed on the basis of two AS3935
sensors\footnote{\url{https://github.com/eddyem/stm32samples/tree/master/F1:F103/AS3935-lightning}};
\item backup network connection to the BTA control system for obtaining weather data in adverse
situations;
\item network connection to UPS in main server's rack, allowing power loss detection.
\end{itemize}

The variety of sensors makes it possible to close the domes and park the telescopes in an emergency
situation even if the data acquisition software has failed. First  data from telescopes operating in
the ``semi-automatic'' mode are already being published \citep[e.g.][]{Vlasyuk2023, Yakovlev2023}.
However, for a complete picture~--- determining the possibility of starting observations and
choosing from the list of objects those that are in the clear part of the sky, in order to fully
robotise the process of organising observations on the telescopes~--- multichannel monitoring of the
``sky temperature'' was lacking.

The existing complex of optical sky observation~\citep{Komarov2022, Komarov2025} is located at a
considerable distance (on the tower of the Zeiss--1000 telescope) and often does not reflect the
real state of cloudiness. Moreover, it is the IR range that allows a more complete picture of the
availability of certain directions in the sky for optical observations to be made, without complex
image analysis.

\begin{figure}
\centering
\includegraphics[height=0.3\textheight]{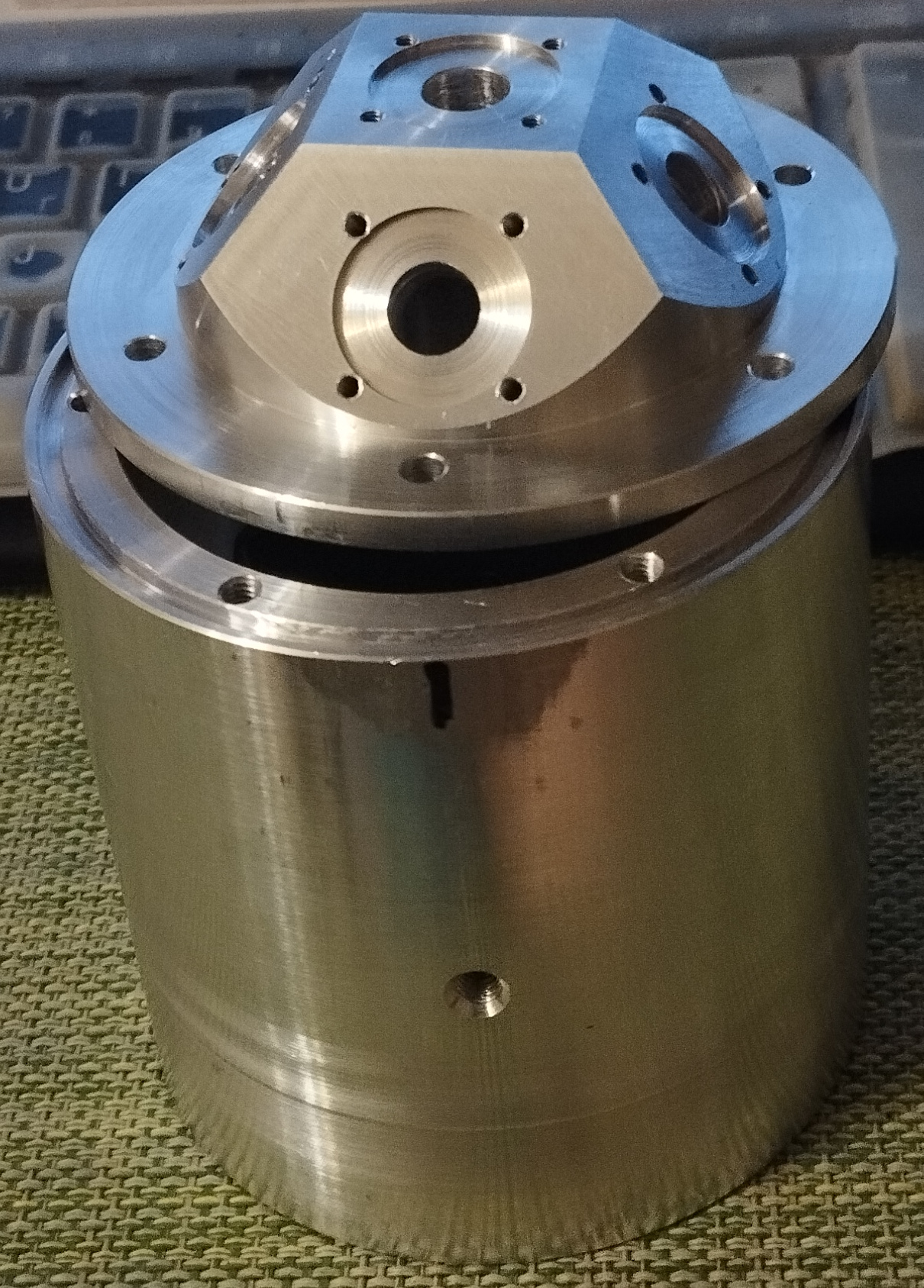}
\caption{IR camera housing}
\label{irhousing}
\end{figure}

\section{Camera design and capabilities}

The camera is based on five MLX90640
sensors\footnote{\url{https://www.melexis.com/en/documents/documentation/datasheets/datasheet-mlx90640}},
 whose parameters are given in the table below.

\begin{center}
\begin{tabular}{ll}
\textbf{Parameter} & \textbf{Value} \\
Spectral range & $5.5\ldots14\,\mu$m \\
Measured temperature range & $-40\ldots+300\degr$C \\
Operating temperature & $-40\ldots+80\degr$C \\
Resolution & $32\times24$ pixels \\
Field of view & $110\degr\times75\degr$ \\
Interface & I2C, 400\,kHz \\
\end{tabular}
\end{center}

The housing (see~Fig.~\ref{irhousing}) is designed such that four sensors are arranged at $90\degr$
increments and with such an inclination to the horizon that their lower boundary of the sensitivity
region is $10\degr$ above the horizon, and the ``blind zone'' at the zenith is $5\degr$. The overlap
of images in azimuth is $20\degr$ in the lower part and increases upward. The ``blind zone'' is
covered by the fifth sensor directed at the zenith. All sensors are protected from precipitation by
chalcogenide windows transparent in the operating range. Each pixel covers about 10~square degrees
of sky.

The original software for processing ``raw'' data from the sensors to obtain temperature maps turned
out to be too demanding on microcontroller resources and, to put it mildly, insufficient in speed.
Based on the STM32F303CBT6 microcontroller (MCU), a primary data processing
module\footnote{\url{https://github.com/eddyem/stm32samples/tree/master/F3:F303/MLX90640-allsky}}
was developed, allowing ready-made thermal maps to be read via USB (CDC interface) or UART (over
optical converter).

Summary characteristics of the data acquisition system:
\begin{itemize}
\item MCU STM32F303CBT6 (72 MHz);
\item BME280 module (external temperature, humidity and atmospheric pressure sensor);
\item four NTC thermistors for measuring the cover temperature;
\item galvanically isolated power supply with lightning protection;
\item optical fibre for data transmission via serial interface converters;
\item microcontroller heating transistor;
\item two cover heating transistors (manual and automatic modes);
\item diagnostic PWM output with duty cycle
  $Dc=(35\degr\mathrm{C}-T_{ambient}+T_{sky})\cdot2.5:0\ldots100$
\end{itemize}

For maximum lightning protection of the camera in the ``outdoor version'', data transmission is
performed via an optical extender, and power (12\,V and 3.3\,V) is supplied to the printed
circuit board through a lightning protection circuit and galvanically isolated DC-DC converters.

Two powerful field-effect transistors (FET) operating as a current source are built into the upper
cover of the camera for heating in case of precipitation or icing. Using four NTC thermistors, as
well as a BME280 sensor located under the ``skirt'' of the camera housing, the microcontroller can
determine weather conditions and the temperature of the camera housing, maintaining the temperature
above the dew point or $+5\degr$C under frost conditions at high humidity. If necessary, the
microcontroller itself can also be heated by means of a compact FET located on the opposite side of
the printed circuit board.

To read the resistances of the NTC thermistors, a simple voltage divider circuit is used; the second
arm consists of precision resistors with the same resistance (10\,k$\Omega$). Conversion of the read
ADC data into temperature is performed by binary search over a precomputed table with linear
approximation on the found segment. Replacing polynomial interpolation with linear, even when
tabular data are spaced every $2-3\degr$C, gives a smaller error than the sensor error (about
$\pm1.5\degr$C).

All five sensors are connected to a common I2C bus; sensor addressing was set during preliminary
assembly. If a sensor needs to be replaced, it can be assigned the required address using additional
commands from the control protocol.

The text control protocol allows working with the camera both directly from a terminal and using
auxiliary software. In ``human-readable'' form, data are output either in ASCII pseudo-graphics
format or as a temperature map in text floating-point format. For convenience of third-party
software, it is possible to read information in binary form (16-bit signed integers, little-endian,
storing the temperature value multiplied by 10 in each pixel).

The control protocol has the format \verb'command [parameter [= value]]', where ``command'' is a
command, ``parameter'' is the channel number for setter or getter (for example, the sensor
number); ``value'' is the value of the variable being changed in a setter. Commands can be divided
into the following groups:
\begin{itemize}
\item Image handling:
  \begin{description}
  \item[acqtime] acquisition time (in milliseconds from microcontroller start) when the image was acquired;
  \item[ascii, binary, tempmap] output of the image as ASCII pseudographics, binary, or text temperature map;
  \item[cartoon] (only for fast USB connection): display of all images in ASCII pseudographics each time they
  are updated.
  \end{description}
\item
  Service commands:
  \begin{description}
  \item[listids, mlxaddr] list of connected sensors identifiers;
  \item[mlxdump] dump of sensor calibration parameters;
  \item[state] current state of the data acquisition finite state machine;
  \item[mlxcont, mlxpause, mlxstop] control of the finite state machine for continuous sensor polling.
  \end{description}
\item
  Weather parameters:
  \begin{description}
  \item[environ] obtaining data on air temperature, relative humidity, atmospheric pressure, and calculated
  dew point;
  \item[bmereinit] reinitialisation of the BME280 sensor;
  \item[ntc] temperatures measured by four thermistors.
  \end{description}
\item
  Cover heating control:
  \begin{description}
  \item[autoheater, setheater, clearheater] selection of operating mode, setting and resetting the specified
  temperature.
  \item[pwm] manual setting of PWM duty cycle on the gates of the heating FETs.
  \end{description}
\item
  Additional commands:
  \begin{description}
  \item[adc, dac] ``raw'' values measured by the ADC or set on the DAC controlling printed circuit board
  heating;
  \item[mcutemp, mcuvdd] temperature and supply voltage of the MCU;
  \item[reset, sendstr, time] reset of the MCU, sending service messages to the second interface (from USB to
  UART and back), current value of millisecond counters since MCU power-on (or last reset).
  \end{description}
\item
  Debug commands:
  \begin{description}
  \item[iicscan, iicaddr, iicspeed] scanning devices connected to the I2C bus, changing the identifier of the
  active device and bus speed;
  \item[readreg, writedata] reading/writing data;
  \item[hwaddr] changing the sensor's I2C identifier stored in flash memory.
  \end{description}
\end{itemize}

The full data acquisition cycle from all five sensors takes about one second, so in fact the polling
rate is limited by the interface speed, and if via USB it reaches 10--11~Mbaud, then the optical
converter limits serial speed to 115200~baud, which is close to the amount of information
transmitted over the network for polling all five sensors.

The main acquisition loop polls all five sensors in turn for readiness of the next frame. If a
positive response is received, reading of ``raw'' data via DMA is started. In the MCU RAM, data
(both factory calibrations and the last image) are stored in ``raw'' form, which reduces RAM
consumption (the microcode consumes 38852\,B of RAM out of the available 40960\,B). Conversion to
temperature data is performed on user request. Calculation of factory corrections takes about
0.5\,ms, and calculation of the temperature map~--- about 8\,ms.

\begin{figure}[h]
    \centering
    \includegraphics[height=0.3\textheight]{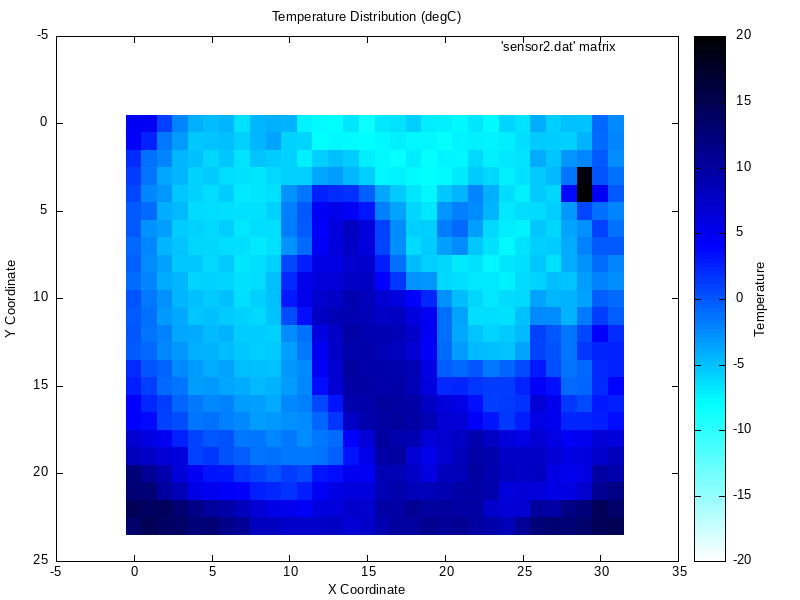}
    \caption{A patch of cloudy sky}
    \label{cloudysky}
\end{figure}

\begin{figure}
    \centering
    \includegraphics[height=0.3\textheight]{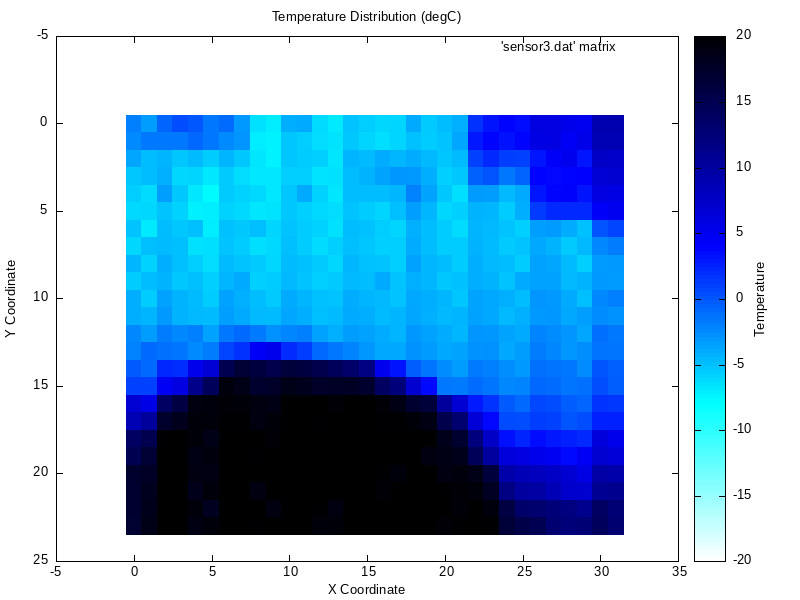}
    \caption{Image of the telescope dome against the sky background}
    \label{teldome}
\end{figure}

\section{First results}
Cloudiness assessment is usually carried out by analysing the difference between the ``sky
temperature'' in a given region and the ambient temperature $\Delta T = T_{sky} - T_{ambient}$ due
to reflection by the cloud layer of IR radiation from the Earth's surface~\citep{Mims2011}.
Measurements showed good contrast between clouds and clear sky: if for a clear sky $\Delta T$
reaches as low as $-50\degr$C, then for dense clouds it is above $-5\degr$C. In dense fog this value
is around zero. For example, in Fig.~\ref{cloudysky} a patch of cloudy sky is shown. The colour
displays the value $T_{sky}$; the ambient temperature at the time of measurement was~$19\degr$C. In
Fig.~\ref{teldome}~it is noticeable how the image of the dome stands out in the lower left part of
the image against the background of a sky with weak cloudiness (during trial operation the camera
was installed on the telescope railing without a tall mast).

Analysis of individual ``temperature maps'' showed that occasionally so-called ``hot pixels'' appear
in the images: regions with elevated temperature. Median averaging of a stack of five to ten
sequentially obtained images helps to get rid of some of these artefacts, slightly distorting the
real cloudiness pattern, which does not have time to change sufficiently over a time interval not
exceeding 15~seconds. Despite the declared factory calibration of the sensors, a periodic structure
is visible, especially noticeable in images with small temperature variation. Possibly, for finer
processing, additional calibration under a completely clear sky and in fog will be needed.

In images of a clear sky, an ``artefact'' moving with time was noted~--- the image of the Sun.
Having accumulated a sufficient number of images of a clear sky with different altitudes and
azimuths of the Sun, it is possible to perform coordinate calibration of the data (except for the
northern sector) in order to be able to ``stitch'' five images into one for better visual
perception, as well as to convert the temperature map from pixel to alt-azimuth coordinates.

\section*{Conclusion}
Trial operation of the camera showed the advantage of IR sky survey over optical: despite lower
resolution, analysis of temperature data allows estimating the density of the cloud layer and its
distribution in space~--- for example, for selecting an observation target if clouds occupy only a
small region of the sky near the horizon.

The further direction of work aims to construct a composition of five images into one characterising
the cloudiness distribution over specified coordinates, as well as to integrate the obtained data
into the process of controlling observations on the ``Astro-M'' complex.

\end{document}